%% file: main.tex
\documentclass{aa}
\modulolinenumbers[0]
\usepackage{etoolbox}

\AtBeginDocument{%
  \nolinenumbers%              apaga la numeración de líneas
  \let\linenumbers\relax%      evita que la clase la vuelva a activar
  \pagestyle{plain}%           cabeceras de las demás páginas
  \apptocmd{\maketitle}{\thispagestyle{plain}}{}{}%
}

\usepackage{graphicx}
\usepackage{txfonts} % fuentes del template oficial de A&A (Times y títulos en sans serif)
\usepackage[utf8]{inputenc}
\usepackage[T1]{fontenc}
\usepackage{amssymb}
\usepackage{amsmath}
\usepackage{url}
\usepackage[font=small]{caption}
\usepackage{xcolor}
\usepackage[colorlinks=true, citecolor=blue, linkcolor=black, urlcolor=black]{hyperref}
\usepackage{xspace}
\usepackage{listings}
\usepackage{booktabs}

\newcommand{\gchop}{\texttt{GalaxyChop}\xspace}
\newcommand{\python}{\texttt{Python}\xspace}
\newcommand{\sklearn}{\texttt{Scikit-Learn}\xspace}
\newcommand{\gal}{\texttt{Galaxy}\xspace}
\newcommand{\dgal}{\texttt{DecomposedGalaxy}\xspace}

\lstdefinestyle{rev}{
  basicstyle=\footnotesize\ttfamily\color{red},
  keywordstyle=\color{red}\bfseries,
  commentstyle=\color{red}\itshape,
  stringstyle=\color{red},
  rulecolor=\color{red}
}

\begin{document}

    \title{Simplifying the reproduction of the dynamical decomposition of simulated galaxies with a modular pipeline architecture}

    \author{J.~B.~Cabral\inst{\ref{conae},\ref{famaf}}\corrauth{jbcabral@unc.edu.ar}
    \and V.~A.~Cristiani\inst{\ref{iate},\ref{oac}}\email{valeria.cristiani@unc.edu.ar}
    \and B.~Celiz\inst{\ref{famaf},\ref{iate}}\email{bruno.celiz@mi.unc.edu.ar}
    \and D.~Stauber\inst{\ref{famaf},\ref{ifeg}}\email{daniela.stauber@unc.edu.ar}
    }
    
    \institute{Comisión Nacional de Actividades Espaciales (CONAE), Centro Espacial Teófilo Tabanera, Ruta C45 km 8, Falda del Cañete, X5187XAC, Córdoba, Argentina\label{conae}
    \and Facultad de Matemática, Astronomía, Física y Computación, Universidad Nacional de Córdoba, Córdoba, Argentina\label{famaf}
    \and Instituto de Astronomía Teórica y Experimental (IATE), CONICET--Universidad Nacional de Córdoba, Laprida 922, Córdoba, X5000BGR, Córdoba, Argentina\label{iate}
    \and Observatorio Astronómico de Córdoba, Universidad Nacional de Córdoba, Laprida 854, Córdoba, X5000BGR, Córdoba, Argentina\label{oac}
    \and Instituto de Física Enrique Gaviola (IFEG), CONICET--Universidad Nacional de Córdoba, Av. Medina Allende s/n, Ciudad Universitaria, Córdoba, X5000HUA, Córdoba, Argentina\label{ifeg}
    }

\titlerunning{Simplifying the reproduction of the dynamical decomposition of simulated galaxies}
\authorrunning{Cabral et al.}
\date{Received ?? / Accepted ??}
   
% ELIMINADO: \abstract{We present a refactoring and stable version of \gchop, a \python library for the dynamical decomposition of galaxies from numerical simulations. The original prototype had limitations for the analysis of large samples: it ignored the center of mass velocity of the galaxies, it computed the potential energy with a \texttt{Fortran90} subroutine that required a compiler at installation, and it had no standard format to save decomposed galaxies or their membership probabilities. The new version introduces: 1) uniform interfaces for the preprocessing steps and the decomposition methods, inspired by the \sklearn API, which can be chained in \textit{pipelines}; 2) a centering on the center of mass with velocity correction, and two \textit{backends} in pure \python (\texttt{NumPy} and \texttt{Numba}) for the potential energy, where \texttt{Numba} is between 3 and 24 times faster than \texttt{NumPy} for $10^3$ to $10^4$ particles; 3) a class for decomposed galaxies that keeps the membership probabilities, together with a versioned \texttt{HDF5} format and a command line interface; and 4) the fix of an error in the common decomposition flow that could assign particles to the wrong component. We also include \texttt{TemplateTransfer}, a supervised decomposer that learns from existing decompositions, and we use it to transfer the criterion of six decomposition methods from a galaxy of IllustrisTNG to a model with known components, where the average precision of the disk ranges from 0.89 to 0.98. \gchop is free software under the MIT license.}

\abstract
  % context
  {The dynamical decomposition of simulated galaxies separates their stellar disk and spheroid, and there is no single accepted criterion to do it. \gchop is a \python library that implements several decomposition methods, but its first version had limitations for the analysis of large samples: it ignored the center of mass velocity of the galaxies, it computed the potential energy with a \texttt{Fortran90} subroutine that required a compiler at installation, and it had no standard format to save decomposed galaxies or their membership probabilities.}
  % aims
  {We present a refactoring and the first stable version of \gchop, which addresses these limitations and makes it easier to build customized \textit{pipelines} for simulated galaxies.}
  % methods
  {The new version introduces: 1) uniform interfaces for the preprocessing steps and the decomposition methods, inspired by the \sklearn API, which can be chained in \textit{pipelines}; 2) a centering on the center of mass with velocity correction, and two \textit{backends} in pure \python (\texttt{NumPy} and \texttt{Numba}) for the potential energy; 3) a class for decomposed galaxies that keeps the membership probabilities, together with a versioned \texttt{HDF5} format and a command line interface; and 4) the fix of an error in the common decomposition flow that could assign particles to the wrong component. We also include \texttt{TemplateTransfer}, a supervised decomposer that learns from existing decompositions. We validate the library by decomposing a galaxy of IllustrisTNG with the six methods through the same interface, and by transferring the criterion of each method to a model with known components.}
  % results
  {\texttt{Numba} is between 3 and 24 times faster than \texttt{NumPy} for $10^3$ to $10^4$ particles. The six methods give a stellar mass fraction of the disk of the TNG galaxy that goes from 57\,\% to 86\,\%. After the transfer, the average precision on the model with known components ranges from 0.89 to 0.98 for the disk and from 0.84 to 0.96 for the spheroid.}
  % conclusions
  {The uniform interface allows us to obtain and compare, with a few lines, the outputs of several methods on the same galaxy, and a supervised decomposer fits into the same interface as the unsupervised ones. \gchop is free software under the MIT license.}


\maketitle

% \linenumbers

\section{Introduction}\label{sec:intro}

Galaxies are gravitationally bound systems formed by different stellar components, mainly disks supported by rotation and spheroids supported by velocity dispersion, whose formation and evolution histories are coupled. Separating them allows us to study each component on its own, their interaction and evolution; for this reason, the dynamical decomposition of galaxies, based on the energy and the angular momentum of their stellar particles \citep{Abadi2003}, is a central tool in the study of galaxy formation. The most advanced hydrodynamical cosmological simulations make it possible to analyze samples of thousands of galaxies with unprecedented resolution, with some of them formed by more than $10^6$ stellar particles, as in the highest resolution versions of IllustrisTNG \citep{Nelson2019, Pillepich-2018, Springel-2018, Nelson-2018, Naiman-2018, Marinacci-2018} or \textsc{EAGLE} \citep{EAGLE2015, Crain-2015-EAGLE}.

The pioneering work on the dynamical decomposition of simulated galaxies is that of \citet{Abadi2003}. They proposed assigning each stellar particle to a component based on its ``circularity parameter'' $\epsilon$. This parameter is the ratio between the $z$-component of the angular momentum and the circular angular momentum of the stellar particle. Due to its simplicity and efficiency, this scheme has been widely adopted in numerous works \citep[e.g.,][]{Tissera2012,Vogelsberger2014,Marinacci2014}; more recently, \citet{Du2019} incorporated unsupervised machine learning techniques to identify kinematic structures without defining thresholds a priori. In this context, \citet{Cristiani2024} presented the method \texttt{JEHistogram}, which extends the one by \citet{Abadi2003} by also considering the energy distribution of the particles, and evaluated it against five other methods on galaxies in equilibrium, using metrics such as completeness and purity, scale lengths, density profiles, and velocity profiles.

In addition, \citet{Cristiani2024} presented and used a prototype version of the software \gchop that integrated with the scientific \python stack, gathered these five methods together with \texttt{JEHistogram} under a single interface, and standardized the input data and the analysis of the results. The package can be applied both to synthetically generated galaxy models \citep[see \texttt{GalIC},][]{GALIC2014} and to galaxies extracted from cosmological simulations. Since all these methods depend on the energy and the angular momentum in the reference frame of the galaxy, it also provided tools to center and align them and, in general, to compute the potential energy of their particles.

Nevertheless, that version has limitations that make it difficult to use on large samples: i) the preprocessing does not consider that the center of mass velocity of galaxies extracted from cosmological simulations is not zero, due to their peculiar velocities inside the cosmological box, so the angular momentum and the decomposition are biased; ii) the potential is computed by direct summation, with complexity $\mathcal{O}(n^2)$, and for galaxies with more than $10^7$ particles (including stars, gas and dark matter) its cost becomes prohibitive when analyzing hundreds or thousands of galaxies, especially because the energy, and with it the circularity parameter $\epsilon$, is the basis of all the implemented methods; iii) the \texttt{Fortran90} subroutine requires a compiler at installation time, which limits the portability of the package across operating systems and computing environments; and iv) the \texttt{Components} object stores only labels and global mass fractions, without a standard format to save and retrieve decomposed galaxies or to keep the membership probabilities provided by methods based on Gaussian mixtures \citep{Du2019, Obreja-2018}.

In this work, we present a refactoring of \gchop that addresses these limitations and makes it easier to build customized \textit{pipelines} for simulated galaxies. Our contributions are fourfold. 1) A modular architecture inspired by the \sklearn API \citep{Buitinck-2013}, with uniform interfaces for transformers and decomposition methods, and configurable \textit{pipelines} that chain preprocessing and decomposition, including a centering by center of mass with velocity correction that does not require the potential and an optional crop (\texttt{Cutter}) at a multiple of the stellar half-mass radius (limitations i and ii). 2) The replacement of the \texttt{Fortran90} subroutine by two \textit{backends} in pure \python \citep[\texttt{Numba},][and \texttt{NumPy}]{Lam-2015}, with \texttt{Numba} as the default option (limitations ii and iii). 3) The \dgal class, which keeps the assignment and the membership probabilities of each particle, together with a versioned \texttt{HDF5} persistence format, a command line interface, and visualization tools for each component (limitation iv). 4) The fix of a bug in the common decomposition flow that could silently assign particles to the wrong component in all methods.

The paper is organized as follows. In Section~\ref{sec:refactoring}, we describe \gchop: the data structures (Section~\ref{sec:galaxy}), the uniform interfaces and the \textit{pipelines} (Section~\ref{sec:arch}), the supervised decomposer \texttt{TemplateTransfer} (Section~\ref{sec:template}), the preprocessing steps, including the potential energy backends and their performance (Section~\ref{sec:transformers}), the data persistence, the projected maps and the command line interface (Sections~\ref{sec:io} to~\ref{sec:cli}), and the software quality (Section~\ref{sec:quality}). In Section~\ref{sec:validation}, we apply the six decomposition methods to a galaxy of IllustrisTNG, and in Section~\ref{sec:transfer}, we use \texttt{TemplateTransfer} to transfer the criterion of each method to a model with known components. Finally, in Section~\ref{sec:discussion}, we present the discussion and conclusions.

\section{Refactoring}\label{sec:refactoring}

In this section, we describe the architecture of the new version and the preprocessing steps: the computation of the potential energy, the centering, the alignment, and the cropping. We present them in the usual order, but each step is optional and independent. The user can skip them, for example, if the galaxy is already centered or already has its potential computed. They can also chain the order of the steps when this is scientifically appropriate, respecting the dependencies of each one of them (for example, centering by minimum potential requires that the potential has already been computed).

\subsection{Galaxies, particle sets and components}\label{sec:galaxy}

Before describing the steps, it is worth stating what a galaxy is for \gchop. A galaxy is a triple
\begin{equation}
    g = (S, G, DM),
    \label{eq:galaxy}
\end{equation}
where $S$, $G$, and $DM$ are the particle sets of stars, gas, and dark matter, respectively (in the code, \texttt{stars}, \texttt{gas}, and \texttt{dark\_matter}). Each set $X \in \{S, G, DM\}$ is a \texttt{ParticleSet} object made of a particle type, a softening length $\epsilon_s$ shared by the whole set, and $n$ particles
\begin{equation}
    X = \left\{ \left( m_i,\ \mathbf{r}_i,\ \mathbf{v}_i,\ \Phi_i \right) \right\}_{i=1}^{n},
    \label{eq:particleset}
\end{equation}
with mass $m_i$, position $\mathbf{r}_i = (x_i, y_i, z_i)$, velocity $\mathbf{v}_i = (v_{x,i}, v_{y,i}, v_{z,i})$, and specific potential energy $\Phi_i$. The data are stored with physical units ($M_\odot$, kpc, and km\,s$^{-1}$), and the potential is optional: its default value is zero, and a flag indicates whether it has already been computed. From these data, each set derives automatically the kinetic energy, the total energy, the specific angular momentum, and the radius of each particle, as well as the circular velocity. Since the total energy depends on the potential, the galaxy requires that the potential is computed for all three components or for none of them. Both $g$ and each set are immutable.

In \python, a galaxy can be built with the function \texttt{mkgalaxy()}, which receives the masses, positions, and velocities of each particle type, or read from an \texttt{HDF5} file. Code~\ref{code:galaxy} starts from an already created galaxy and queries some of its properties.

\begin{lstlisting}[language=Python, caption={Query of the properties of an already created galaxy.}, label=code:galaxy]
import galaxychop as gchop

# gal is an already created Galaxy, e.g. loaded from disk
gal = gchop.read_hdf5("galaxy.h5")

gal.stars                # ParticleSet with the stellar particles
gal.has_potential_       # True if the potential was already computed
gal.stars.total_mass()   # total stellar mass, in solar masses
gal.stars.radius_        # distance of each star to the origin
gal.stars.Jz_            # z component of the specific angular momentum
\end{lstlisting}

\begin{figure*}[!t]
\centering
\resizebox{\hsize}{!}{\includegraphics{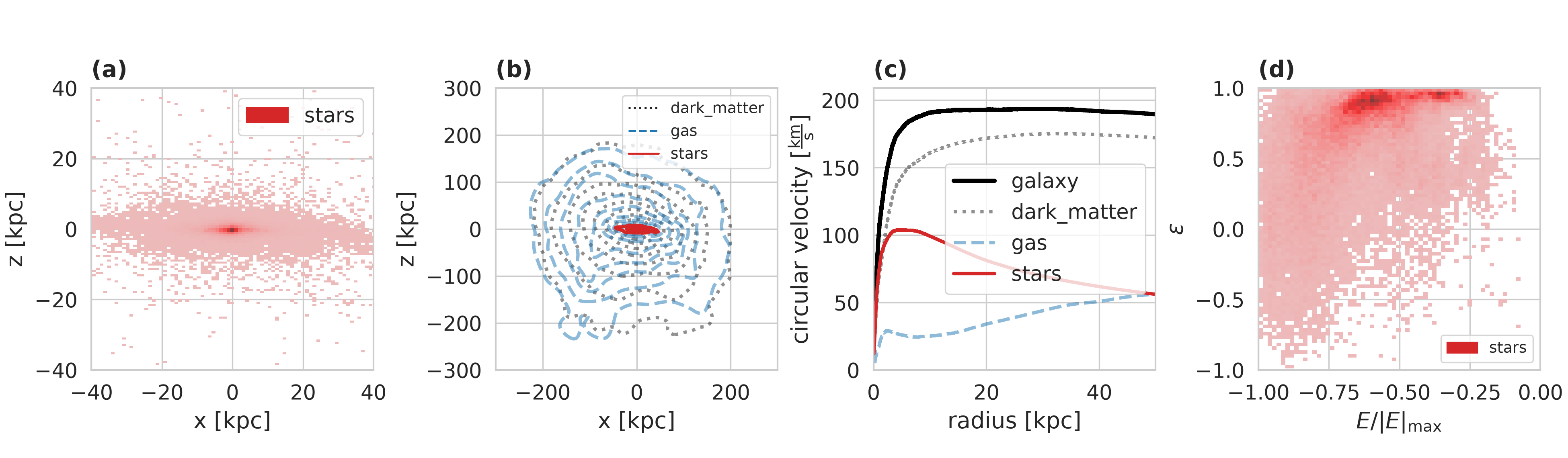}}
% ELIMINADO: \caption{Examples of the plots of the \texttt{plot} accessor of a \gal. The galaxy is generated with AGAMA \citep{Vasiliev-2019} and has 35146 stellar and 126052 dark matter particles. (a) Bivariate histogram of the stellar positions in the $XZ$ plane. (b) Bivariate probability density of the dark matter (dotted black line), gas (dashed blue line) and stellar positions (red line) in the $XY$ plane. (c) Rotation curve of the whole galaxy and of each particle type as a function of radius. (d) Stellar dynamics: normalized energy against circularity parameter $\epsilon$.}
\caption{Examples of the plots of the \texttt{plot} accessor of a \gal. The galaxy is the TNG galaxy used in Section~\ref{sec:validation}, with 37\,393 stellar, 155\,101 dark matter, and 80\,153 gas particles. (a) Bivariate histogram of the stellar positions in the $XZ$ plane, within 40~kpc of the center. (b) Bivariate probability density of the dark matter (dotted black line), gas (dashed blue line), and stellar positions (red line) in the $XZ$ plane. (c) Rotation curve of the whole galaxy and of each particle type as a function of radius. (d) Stellar dynamics: normalized energy $E/|E|_{\mathrm{max}}$ against circularity parameter $\epsilon$.}
\label{fig:galaxy_plots}
\end{figure*}

Besides the derived properties, \gal includes tools to inspect and export the data. The main one is \texttt{plot}, which is neither a method nor a simple attribute, but an \textit{accessor}, the same pattern that \texttt{Pandas} uses in \texttt{DataFrame.plot} \citep{McKinney-2010}. It is an object obtained from the galaxy (\texttt{gal.plot}) that allows us to see the same data in another way, as a plottable object, without modifying them and without adding to the \gal class one method for each kind of plot. The accessor can be called directly, for example \texttt{gal.plot("hist2d")}, or through its methods: univariate and bivariate histograms and probability densities of any property, separated by particle type; the rotation curve; and, once the potential is computed, plots of the stellar dynamics, with the normalized energy, the angular momentum, and the circularity parameter $\epsilon$. For example, \texttt{gal.plot.hist2d(x="x", y="z")} plots the distribution of the particles in the $XZ$ plane, and \texttt{gal.plot.rotation\_curve()} plots the circular velocity as a function of the radius (Fig.~\ref{fig:galaxy_plots}). Other tools are \texttt{stellar\_dynamics()}, which computes the circularity parameter of the stars; \texttt{to\_dataframe()} and \texttt{to\_dict()}, which convert the data to \texttt{pandas} and to dictionaries; \texttt{total\_mass()}, which returns the total mass; \texttt{copy()}, which creates an independent copy; and \texttt{to\_hdf5()}, which saves the galaxy to disk (Section~\ref{sec:io}).

When a decomposition method is applied, the result is a \dgal, a subclass of \gal that keeps the same triple $(S, G, DM)$, but in which each set is a \texttt{DecomposedParticleSet}, a subclass of \texttt{ParticleSet}. Besides the physical properties, each particle stores the index of the component to which it was assigned (\texttt{components}, with \texttt{NaN} if it belongs to none; this is the case of the dark matter, the gas, and the stars with non finite dynamics, which are labeled with their particle type), its name (\texttt{labels}, for example disk, bulge, or halo), and the membership probabilities for each component (\texttt{probabilities}). The latter are meaningful in probabilistic methods, such as Gaussian Mixtures, and are \texttt{NaN} in deterministic methods, which is indicated by the attribute \texttt{has\_probabilities}. The \dgal also records the name of the method used (\texttt{method}) and the correspondence between indices and component names (\texttt{component\_name} \texttt{\_mapping}). Since they are subclasses, everything described for \gal and \texttt{ParticleSet}, including the \texttt{plot} accessor, remains available. In this case the accessor is a specialization (\texttt{DecomposedGalaxyPlotter}) that offers the same plots, but groups the particles by component instead of by type, and computes the rotation curve of each component separately, considering the mass of that component as the only source of the potential. The method \texttt{total\_mass()} returns, for each particle type and component, the number of particles, the mass, and the mass fraction. In probabilistic methods, it also reports the probabilistic mass $M_k^{\mathrm{prob}} = \sum_i m_i\, p_{ik}$, where $p_{ik}$ is the probability that particle $i$ belongs to component $k$, which avoids forcing a hard assignment of the ambiguous particles in the region where disk and spheroid overlap. Finally, \texttt{to\_galaxy()} turns a \dgal back into a \gal without components.

Formally, a decomposition into $K$ components turns the galaxy of Eq.~\eqref{eq:galaxy} into a decomposed galaxy

\begin{equation}
    g_{\mathrm{dec}} = (S^{\star}, G^{\star}, DM^{\star}, \mathcal{M}),
    \label{eq:dgalaxy}
\end{equation}

where $\mathcal{M}$ is the method used. Each set $X^{\star} \in \{S^{\star}, G^{\star}, DM^{\star}\}$ adds to the particles of Eq.~\eqref{eq:particleset} their component and their membership probabilities,

\begin{equation}
    X^{\star} = \left\{ \left( m_i,\ \mathbf{r}_i,\ \mathbf{v}_i,\ \Phi_i,\ c_i,\ \mathbf{p}_i \right) \right\}_{i=1}^{n},
    \label{eq:dparticleset}
\end{equation}

where $c_i$ is the component of particle $i$ (for example, disk or spheroid) and $\mathbf{p}_i = (p_{i1}, \dots, p_{iK})$ are its probabilities of belonging to each component. In probabilistic methods, $p_{iK} \geq 0$ and $\sum_k p_{iK} = 1$; in deterministic ones, the probabilities are not defined. With this notation, the mass of component $K$ is

\begin{equation}
    M_K = \sum_{i \,:\, c_i = K} m_i, \qquad M_K^{\mathrm{prob}} = \sum_i m_i\, p_{iK},
    \label{eq:component_mass}
\end{equation}

where the second expression is only defined for probabilistic methods. Finally, if $\pi$ denotes the \texttt{to\_galaxy()} operation, which discards $c_i$, $\mathbf{p}_i$ and $\mathcal{M}$, then $\pi(D(g)) = g$ for every decomposer $D$ (Eq.~\eqref{eq:steps}): decomposing a galaxy only adds information to it and does not modify its physical data.

\subsection{Uniform interfaces, composition and extension}\label{sec:arch}

To facilitate the automated analysis of large galaxy samples, \gchop adopts the API design principles of \sklearn \citep{Buitinck-2013}: i) consistency, all objects share a minimal set of interfaces; ii) inspection, hyperparameters are public and accessible attributes; iii) sensible defaults; and iv) composition, complex processing is built by chaining simple steps. Following this architecture, each processing step is an independent object, and there are two kinds of steps: i) \textit{transformers}, which implement a \texttt{transform()} method that receives a galaxy and returns a copy with some property changed (centered, aligned, cropped, or with its potential computed); and ii) \textit{decomposers}, which implement a \texttt{decompose()} method that receives a \gal and returns a \dgal.
Formally, let $\mathcal{G}$ be the set of all galaxies and $\mathcal{G}_{\mathrm{dec}} \subset \mathcal{G}$ the set of decomposed galaxies (a \dgal is also a \gal). For a particular galaxy $g \in \mathcal{G}$, a transformer $T$ and a decomposer $D$ are functions
\begin{equation}
    T: \mathcal{G} \to \mathcal{G}, \quad g' = T(g); \qquad D: \mathcal{G} \to \mathcal{G}_{\mathrm{dec}}, \quad g_{\mathrm{dec}} = D(g).
    \label{eq:steps}
\end{equation}

Composition takes shape in the \textit{pipeline}, which is mainly built with the \texttt{mkpipe()} function and has a fixed structure: the first $n-1$ steps are transformers, and the last one is always a decomposition method. When it is built, the \textit{pipeline} checks that the intermediate steps implement \texttt{transform()} and that the last one implements \texttt{decompose()}. When its \texttt{decompose()} method is called, the galaxy goes through the transformers in order, and the result is passed to the decomposition method; its \texttt{transform()} method, instead, applies only the transformers and returns the preprocessed galaxy.
In terms of Eq.~\eqref{eq:steps}, a \textit{pipeline} with steps $T_1, \dots, T_{n-1}$ and $D$ is therefore the composition
\begin{equation}
    P = D \circ T_{n-1} \circ \cdots \circ T_1,
    \label{eq:pipeline}
\end{equation}
so that its \texttt{decompose()} method returns $P(g)$, while its \texttt{transform()} method returns only $(T_{n-1} \circ \cdots \circ T_1)(g)$.

\begin{figure}[!t]
\centering
\resizebox{\hsize}{!}{\includegraphics{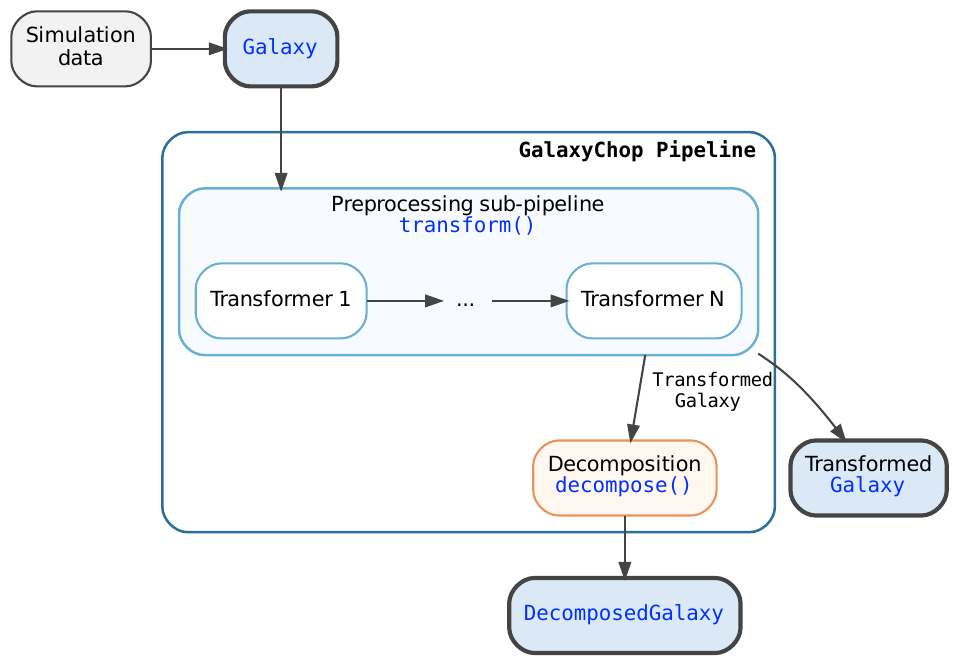}}
\caption{Schematic flow diagram of \gchop. Simulation data are converted into a \gal instance, which enters the \textit{pipeline}. The \textit{pipeline} consists of a preprocessing \textit{subpipeline}, with one or more transformers applied in order through their \texttt{transform()} method, and a dynamical decomposition method as the last step. The \textit{pipeline} has two outputs: its \texttt{transform()} method applies only the transformers and returns a transformed \gal, while its \texttt{decompose()} method passes that galaxy to the decomposition method and returns a \dgal. The \dgal is a subclass of \gal whose particle sets (\texttt{DecomposedParticleSet}) store, in addition to the physical properties, the assigned component, the label, and the membership probabilities of each particle.}
\label{fig:diag_de_flujo}
\end{figure}

In Fig.~\ref{fig:diag_de_flujo}, we show a schematic view of the processing stages available in \gchop. As in the \sklearn API, the hyperparameters of each method have sensible default values, except for the \texttt{TemplateTransfer} classifier (Section~\ref{sec:template}), which must always be provided by the user and appear in the text representation of each object. Finally, adding a new decomposition method only requires defining which dynamical parameters it uses and how it identifies the components from them. Code~\ref{code:mkpipe} shows an example.

\begin{lstlisting}[language=Python, caption={Building a \textit{pipeline} with \texttt{mkpipe()}: access to a step by its name and the two outputs (\texttt{transform()} and \texttt{decompose()}).}, label=code:mkpipe]
import galaxychop as gchop

gal = gchop.read_hdf5("galaxy.h5")

# n-1 transformers followed by one decomposer
pipe = gchop.mkpipe(
    gchop.preproc.Potentializer(backend="numba"),
    gchop.preproc.Centralizer(with_potential=True),
    gchop.preproc.Aligner(r_cut=30),
    gchop.decomposers.JThreshold(eps_cut=0.6),
)

# steps are named after their class in lower case
pipe["aligner"].r_cut  # 30

pgal = pipe.transform(gal)  # Galaxy: only the transformers
dgal = pipe.decompose(gal)  # DecomposedGalaxy

\end{lstlisting}

Unlike \sklearn, where estimators learn a state during training (\texttt{fit()}) and therefore must be mutable, the steps of \gchop do not learn anything from the data. There is one exception: \texttt{TemplateTransfer} (Section~\ref{sec:template}) has a \texttt{fit()} method, but the state it learns belongs to the \sklearn classifier that it wraps. In this case, \texttt{fit()} trains a copy of that classifier and stores it, while the hyperparameters of the decomposer do not change. Galaxies and decomposers are immutable; transformers are plain classes whose parameters can be reassigned, but none of them modifies the galaxy it receives. Each transformer returns a new galaxy, which makes it possible to apply different processing chains to the same data without side effects.

Both kinds of steps are extended in the same way: by subclassing an abstract base class and implementing a small number of methods. A new transformer inherits from \texttt{GalaxyTransformerABC} that force to implements the \texttt{transform()} method, which applies the change to the galaxy, and \texttt{checker()}, which tells whether a galaxy has already been processed (for example, \texttt{is\_centered}). A new decomposer inherits from \texttt{GalaxyDecomposerABC} and implements \texttt{get\_attributes()}, which selects the dynamical parameters, and \texttt{split()}, which assigns the components from them. Optionally, it can also define how to give physical names to the components. The rest of the work is done by the \texttt{decompose()} method of the base class, which checks that the galaxy is centered and aligned, extracts the stellar dynamics, discards invalid particles, and builds the \dgal. Since the \textit{pipeline} only checks that each step implements \texttt{transform()} or \texttt{decompose()}, any new class can be combined with the existing ones through \texttt{mkpipe()} without further changes.

\subsection{A supervised decomposer}\label{sec:template}

Dynamical decompositions of simulated galaxies range from simple cuts in the circularity parameter \citep{Abadi2003,  Marinacci2014} to unsupervised clustering methods in the space of the normalized binding energy and the angular momentum \citep{Obreja-2018, Obreja-2019, Du2019, Du-2020, Proctor-2024}. Among the latter, \texttt{AutoGaussianMixture} fits, for each galaxy, Gaussian mixture models with between 2 and 15 components and chooses one of them with the Bayesian information criterion (BIC), which is expensive for samples of thousands of galaxies. As a complement, \gchop includes \texttt{TemplateTransfer}, a supervised decomposer that wraps any \sklearn classifier \citep{Pedregosa-2011}. In this sense, it works like a meta-estimator of \sklearn \citep{Buitinck-2013}: it takes an existing base estimator, uses a copy of it internally for learning and making predictions, and implements the regular interface of its own family, which here is that of a decomposer. The classifier is an interchangeable algorithm behind a common interface, so \texttt{TemplateTransfer} follows the \textit{Strategy} design pattern \citep{Gamma-1994} and accepts, for example, a random forest or a nearest neighbors classifier without changes in the rest of the analysis. Its \texttt{fit()} method trains a copy of the classifier with the stars of a set of already decomposed reference galaxies, using as attributes, by default, the normalized energy and the circularity parameters $\epsilon = J_z/J_{\mathrm{circ}}$ and $\epsilon_r = J_p/J_{\mathrm{circ}}$, and weighting each star by its mass when the classifier allows it. In addition, \texttt{fit()} returns the decomposer itself, so it can be placed directly as the last step of a \textit{pipeline}. Then, \texttt{decompose()} predicts the components of new galaxies, with membership probabilities when the classifier provides them. The training is never implicit: if \texttt{fit()} was not called, the classifier received must already be trained.

The reference labels can come from any other decomposer of the package, and also from other sources, as long as they are loaded into a \dgal: for example, from equilibrium models in which the component of each particle is known by construction, such as those generated with AGAMA \citep{Vasiliev-2019} that \citet{Cristiani2024} used to compare decomposition methods; from the \textit{in situ} or \textit{ex situ} origin of the particles; or from expert classifications. All the training galaxies must have the same components, and the package warns if they were decomposed with different methods. Similar supervised approaches were used to reproduce expensive classifications of particles in simulations \citep{Ostdiek-2020, Marini-2022, Tronrud-2022, Sante-2024}.

Nevertheless, \texttt{TemplateTransfer} cannot be better than its training labels, and a classifier trained with one simulation can lose accuracy in galaxies from other codes, physical models or resolutions \citep{Sante-2024}. For this reason, it is advisable to evaluate it with galaxies that were not used to train it, splitting the sample by galaxy and not by particle.

\subsection{About the transformers}\label{sec:transformers}

Although all transformers share the same interface, several of them have algorithmic details that are worth describing, since they determine the cost of the preprocessing and the quality of the decomposition. In the following subsections, we describe them in the usual order of a \textit{pipeline}: 1) the computation of the potential energy (Section~\ref{sec:potential}), whose cost grows as $\mathcal{O}(N^2)$ with the number of particles and which can be done with two interchangeable \textit{backends}; 2) the centering (Section~\ref{sec:centering}), which can use either the particle with the lowest potential energy or the stellar center of mass, and which also corrects the velocities; 3) the alignment (Section~\ref{sec:alignment}), which rotates the whole galaxy using only the angular momentum of the stars within a given radius; and 4) the cropping (Section~\ref{sec:cropping}), which removes the stars beyond a multiple of the stellar half mass radius.

\subsubsection{Potential energy}\label{sec:potential}

The specific potential energy of each particle is obtained by adding the contribution of all the other particles in the galaxy (stars, dark matter and gas):
\begin{equation}
    \Phi_i = -G \sum_{j \neq i} \frac{m_j}{\sqrt{r_{ij}^2 + \varepsilon^2}},
    \label{eq:potential}
\end{equation}

where $r_{ij}$ is the distance between particles $i$ and $j$, and $\varepsilon$ is the largest \textit{softening} of the galaxy. This computation has a time complexity of $\mathcal{O}(N^2)$, with $N$ the total number of particles, and it is usually the most expensive step of the preprocessing. For example, a galaxy with $N = 10^5$ particles requires evaluating $10^{10}$ terms, and storing the full distance matrix would take $\sim$40~GB in single precision.

To deal with this computational cost, the original prototype of \gchop delegated the workload to a parallel \texttt{Fortran90} subroutine. Although this solution was functional and achieved our goals, it required compiling code during the installation and made the packaging and distribution of the project harder. For this reason, in this version we removed the subroutine, so the package is pure \python and does not require compilers. The computation is now done by the \texttt{Potentializer} transformer, which applies the \textit{Strategy} pattern \citep{Gamma-1994}: its only parameter is the \textit{backend}, which selects one of the two available algorithms, interchangeable behind the same interface:
\begin{enumerate}

    \item A vectorized implementation with \texttt{NumPy} \citep{Numpy2011}, which solves Eq.~\eqref{eq:potential} directly and serves as a reference because of its simplicity. Nevertheless, it builds the full distance matrix, so its memory grows as $\mathcal{O}(N^2)$ and it is not recommended for more than $\sim 10^4$ particles.

    \item {An implementation with the \textit{Just-In-Time} compiler \texttt{Numba} \citep{Lam-2015}, which is the default option and compiles into machine code a double loop that evaluates the same sum without storing the distance matrix, so its additional memory grows linearly with $N$. The function is compiled with an explicit signature in single precision (32 bits), and the outer loop is split among threads over the particles, using all the available cores by default. The cost is still $\mathcal{O}(N^2)$, but compilation and parallelism reduce it enough to handle large galaxies without giving up the pure \python packaging. Each \textit{backend} returns, together with the result, a postprocessing function that converts it into a \texttt{NumPy} array.}
\end{enumerate}

\begin{figure}[!t]
\centering
\resizebox{\hsize}{!}{\includegraphics{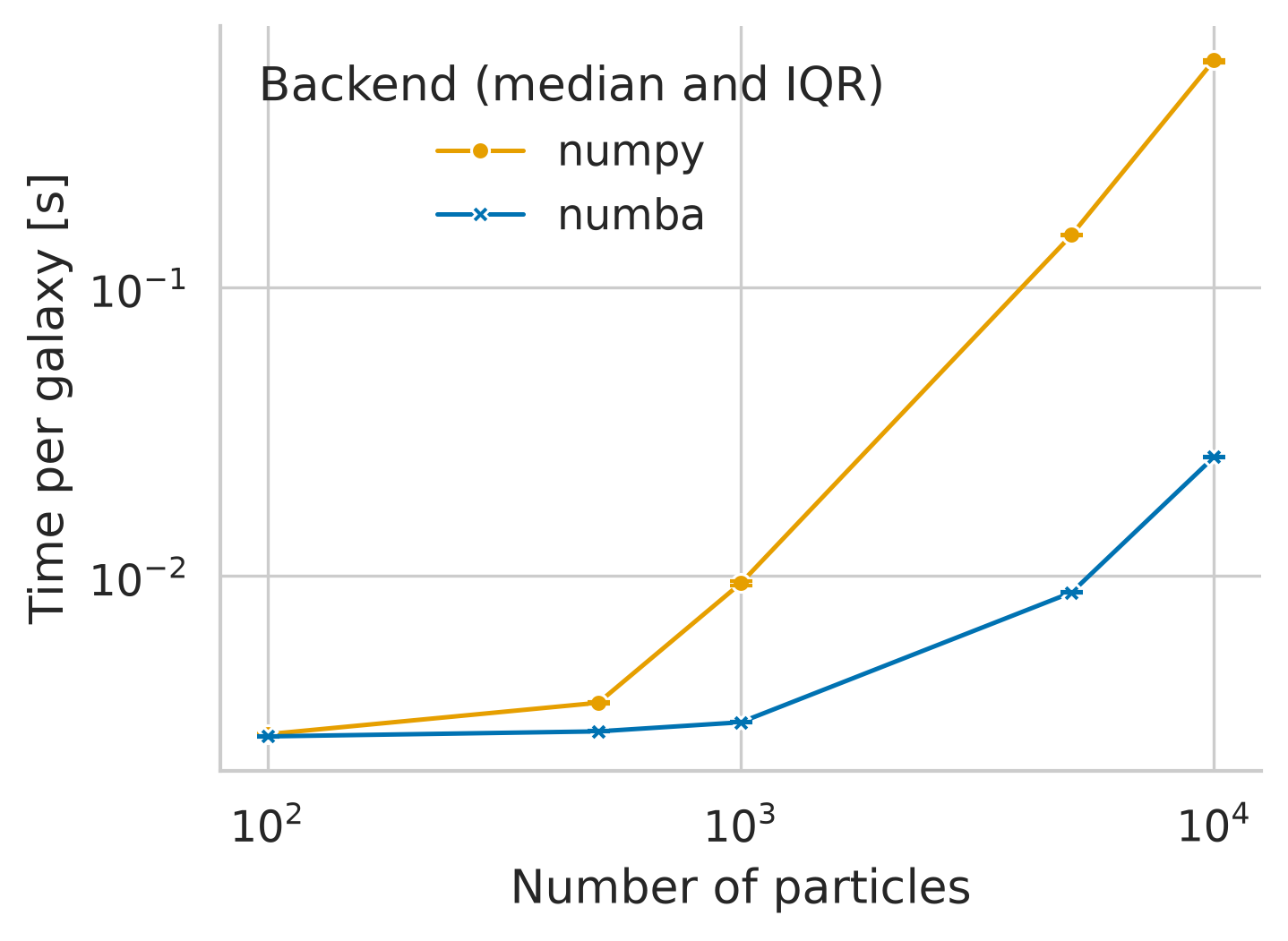}}
\caption{Time to compute the potential energy of a galaxy with the \texttt{NumPy} in orange and \texttt{Numba} in blue \textit{backends}, as a function of the total number of particles. Lines show the median and bars the interquartile range of 100 random synthetic galaxies for each size. The bars are not visible because the interquartile range is at most about 3\% of the median.}
\label{fig:potential_profile}
\end{figure}

Both \textit{backends} operate on single-precision copies of the particle positions and masses, which halves memory usage at a modest cost in numerical accuracy. Since they share this representation, any difference in their performance arises from the implementation of the summation alone. To quantify it, we ran \texttt{Potentializer} on synthetic Hernquist-profile galaxies ranging from $10^2$ to $10^4$ particles, generating 100 random realizations per size and evaluating both \textit{backends} on the same set of galaxies (Fig.~\ref{fig:potential_profile}).

Up to $\sim 5 \times 10^2$ particles, both \textit{backends} run in about 3~ms, as the fixed overhead of the transformer outweighs the cost of the summation itself. Beyond this point, the time of the \texttt{NumPy} \textit{backend} quickly approaches the quadratic scaling of the direct sum, whereas \texttt{Numba} grows more slowly, since its parallel overhead is still being amortized. As a result, the gap between them widens with the number of particles: in terms of median times, \texttt{Numba} is already about three times faster at $10^3$ particles, and roughly 17 and 24 times faster at $5 \times 10^3$ and $10^4$ particles, respectively. The dispersion between galaxies is negligible: at every size, the interquartile range is at most about 3\% of the median, so the bars of Fig.~\ref{fig:potential_profile} are hidden by the markers. All benchmarks were performed on a desktop workstation equipped with an Intel Core i7-11700 processor (8 cores, 16 threads, up to 4.8~GHz) and 64~GB of RAM, running Linux Mint 21.3 with \python 3.14.10, \texttt{NumPy} 2.5.1, \texttt{Numba} 0.68.1 (OpenMP threading layer, 16 threads), and \gchop 1.0rc1.

\subsubsection{Centering}\label{sec:centering}

Centering moves the origin of the reference frame to the center of the galaxy and is implemented in the \texttt{Centralizer} transformer. By default, it takes as the new origin the position of the particle with the lowest potential energy, so the potential must have been computed beforehand. Since, as discussed above, this computation is expensive, \texttt{Centralizer(with\_potential=False)} can also be used, which places the origin at the center of mass of the $N_\star$ stellar particles:

\begin{equation}
    \mathbf{r}_{\mathrm{CM}} = \frac{\sum_{i=1}^{N_\star} m_i \, \mathbf{r}_i}{\sum_{i=1}^{N_\star} m_i},
\end{equation}

where $\mathbf{r}_i = (x_i, y_i, z_i)$. The centered positions are then obtained as

\begin{equation}
    \mathbf{r}_{\mathrm{centered}} = \mathbf{r}_{\mathrm{original}} - \mathbf{r}_{\mathrm{CM}}.
\end{equation}

In both cases, whether the galaxy is centered on the particle with the lowest potential energy or on the center of mass, the velocities are also corrected by subtracting the velocity of the stellar center of mass:

\begin{equation}
    \mathbf{v}_{\mathrm{CM}} = \frac{\sum_{i=1}^{N_\star} m_i \, \mathbf{v}_i}{\sum_{i=1}^{N_\star} m_i},
    \qquad
    \mathbf{v}_{\mathrm{centered}} = \mathbf{v}_{\mathrm{original}} - \mathbf{v}_{\mathrm{CM}},
\end{equation}

where $\mathbf{v}_i = (v_{x,i}, v_{y,i}, v_{z,i})$. At the end of the centering, the galaxy has positions and velocities referred to its own center, so the angular momenta are computed with respect to this new reference frame, which is required for the alignment (Section~\ref{sec:alignment}).

It is worth noting that the potential energy is still required to compute the energy and the circularity of the stellar particles and, therefore, for any of the decomposition methods. Nevertheless, since the potential does not depend on the origin of coordinates, centering by the center of mass allows the galaxy to be centered before or after computing the potential, and it is useful in workflows that do not require the stellar dynamics, such as visualization or alignment. %Moreover, a potential computed only with the stellar particles is not equivalent to that of the whole galaxy, so we do not recommend discarding the dark matter and the gas before this computation.
% B: Comento esta últ oración porque mepa que no hace falta/debería ser obvio que no se puede computar el potencial con sólo las estrellas...
% V: Estoy de acuerdo con B. El q haga la cuenta así no sabe la definicion de energia potencial de un sistema

Finally, in galaxies that are not isolated, for example those undergoing a strong tidal interaction with a nearby satellite or massive group, the center of mass can differ significantly from the position of the particle with the lowest potential energy.

\subsubsection{Alignment}\label{sec:alignment}

The \texttt{Aligner} class, in turn, rotates the system so that the disk of the galaxy coincides with the $XY$ plane; that is, it makes the $z$ axis coincide with the total angular momentum of the stellar particles, $\mathbf{J} = \sum_i m_i\,\mathbf{j}_i$, where $\mathbf{j}_i$ is the specific angular momentum of each particle. The alignment is carried out once the galaxy has been centered (in position and velocity); otherwise, the transformer issues a warning. It optionally takes a cutoff radius that sets the galactocentric distance up to which stars are used to compute $\mathbf{J}$: only those with $r < r_{\mathrm{cut}}$ take part (by default, $r_{\mathrm{cut}} = 30$~kpc), and if no radius is given, all of them are used. The resulting rotation matrix is applied to the positions and velocities of all particle types (stars, dark matter, and gas).

\subsubsection{Cropping}\label{sec:cropping}

Another optional step of the preprocessing is the cropping, which is done through an instance of the \texttt{Cutter} class to keep only the stellar particles within a given radius, expressed as a multiple of the stellar half mass radius (by default, $3\,r_{\star,1/2}$). This means that the dynamical decomposition will not take into account the ``pruned'' particles (those with $r > n\,r_{\star,1/2}$), which avoids considering stars that are very far from the galactic center. The dark matter and gas particles are not modified. Its position among the other steps depends on two constraints: the half mass radius is measured from the origin of the coordinate system, so the galaxy must be centered; and it must follow the potential calculation to preserve the gravitational potential of the entire galaxy rather than just the cropped subset. 
% B: Cambié esta últ frase porque no tiene sentido computar el potencial de un sistema cortado.
In contrast, the crop is independent of the alignment, because the radius is spherical. In addition, the module of this class includes the function \texttt{get\_radius\_half\_mass()}, which gives the half mass radius of a galaxy, either of the whole galaxy or considering only the stellar, gas, or dark matter mass, in case it is not already available.

\subsection{Data persistence and command line interface}\label{sec:io}

Both galaxies and their decomposed versions can be saved to disk and recovered with the functions \texttt{to\_hdf5()} and \texttt{read\_hdf5()}. This makes it possible to keep intermediate results (for example, a galaxy that has already been preprocessed or its decomposition) and, above all, to access them from other programs and languages, without depending on \python or \gchop. For this reason, the format is not defined only by its implementation: it is specified in the project documentation\footnote{\url{https://galaxy-chop.readthedocs.io/en/latest/hdf5_format.html}}, which describes the structure of the file, the names and types of the columns, and the units. Since it is a standard and hierarchical \texttt{HDF5} format \citep{hdf5, Collette-2013}, any language with \texttt{HDF5} support can read it with its own libraries. In fact, the documentation includes reading examples in \python (without \gchop), \texttt{Julia}, \texttt{R}, \texttt{Fortran}, and \texttt{C/C++}.

Each galaxy is stored in a group (\texttt{galaxy} by default) that contains one \textit{dataset} for each particle type (\texttt{stars}, \texttt{dark\_matter}, and \texttt{gas}). In this way, a single file can hold several galaxies. Each \textit{dataset} is a table with one column for each fundamental property: mass, position, velocity, and, if it has been computed, potential. For decomposed galaxies, the component, the label, and the membership probabilities of each particle are added. Derived quantities are not stored, but recomputed when the file is read. The values are saved in fixed units ($M_\odot$, kpc, and km\,s$^{-1}$), defined in the specification itself. The metadata are saved as attributes. At the file level, the format version, the package version, the platform, a timestamp, and arbitrary user metadata (e.g., the simulation, the \textit{snapshot}, or the halo identifier) are recorded. At the group level, the galaxy type and, when it applies, the decomposition method and the mapping between components and names are recorded. Reading is delegated to a reader registered for each version of the format, which guarantees that files generated with earlier versions of the package remain readable. The \textit{softening} is not stored, but specified at the time of reading, and the data are compressed by default.

\subsection{Projected maps and data export}\label{sec:maps}

\begin{figure}[!t]
\centering
\resizebox{\hsize}{!}{\includegraphics{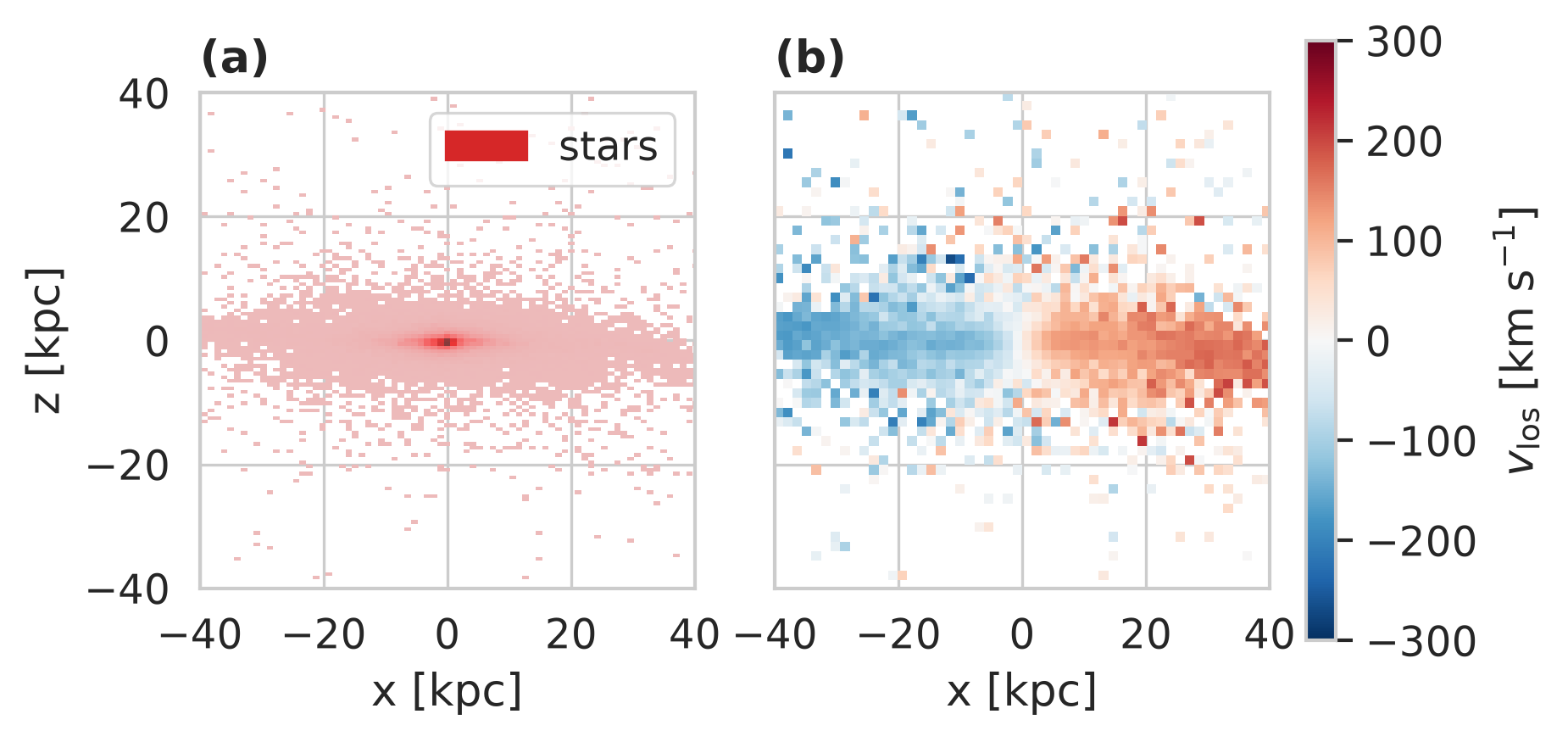}}
% ELIMINADO: \caption{Galaxy seen edge on, the same one of Fig.~\ref{fig:galaxy_plots}. (a) Bivariate histogram of the stellar positions in the $XZ$ plane. (b) Map of the line of sight velocity, weighted by mass, obtained with Code~\ref{code:maps}; pixels without particles are left blank.}
\caption{Galaxy seen edge on, the same one of Fig.~\ref{fig:galaxy_plots}. Both panels cover the same region, from $-40$ to $40$~kpc in $x$ and $z$. (a) Bivariate histogram of the stellar positions in the $XZ$ plane. (b) Map of the line of sight velocity, weighted by mass, obtained with Code~\ref{code:maps}; the color bar gives the velocity in km\,s$^{-1}$, and pixels without particles are left blank.}
\label{fig:maps}
\end{figure}

Projected maps reproduce, from the particles, something like what an integral field unit (IFU) spectrograph would observe. For a centered and aligned galaxy (Sections~\ref{sec:centering} and~\ref{sec:alignment}), the \texttt{projected\_maps()} method projects it onto a square grid of pixels, either face on (\texttt{face-on}, $XY$ plane) or edge on (\texttt{edge-on}, $XZ$ plane), and returns a \texttt{pandas} table with one row per pixel (Code~\ref{code:maps} and Fig.~\ref{fig:maps}). Each pixel summarizes the particles that fall in it, along the whole line of sight, through their number, their mass, the surface mass density, and the mean velocity and the velocity dispersion along the line of sight, both weighted by mass. By default, the stars are projected onto a grid of $50 \times 50$ pixels, whose half width is the 99th percentile of the projected distance to the origin, and the pixels with fewer particles than a configurable minimum are left with undefined velocities, in the same way as a cut in the signal. In a decomposed galaxy, the components can also be projected separately, onto the same grid, so that their masses add up to the map of the whole galaxy. This feature is experimental: it has been tested only in a limited way, and its interface may change in future versions.

\begin{lstlisting}[caption={Projected maps of a galaxy seen edge on.}, label=code:maps]
# center and align the galaxy, which the maps need
gal = gchop.preproc.center(gal)
gal = gchop.preproc.star_align(gal)

# project it as seen edge-on
maps = gal.projected_maps(projection="edge-on", bins=64)

# line of sight velocity as a 2D array (one row per pixel in ``maps``)
vlos = maps.pivot(index="z", columns="x", values="v_los")
plt.pcolormesh(vlos.columns, vlos.index, vlos, cmap="RdBu_r")
\end{lstlisting}

In addition, \gchop offers utilities to analyze the results with external tools. The \texttt{to\_dataframe()} and \texttt{to\_dict()} methods export the particles, with their fundamental and derived properties (for example, the radius or the angular momentum), as \texttt{pandas} tables or as dictionaries. The circular velocity is also computed for each particle type, for the whole galaxy and, in decomposed galaxies, for each component, which allows building rotation curves like those of the \texttt{plot} accessor.

\subsection{Command line interface}\label{sec:cli}

For uses that do not require programming, the package installs the command \texttt{gchop} with four subcommands: \texttt{methods} lists the available decomposition methods; \texttt{info} shows the total mass of a galaxy or of each of its components; \texttt{plot} generates any of the plots of the \texttt{plot} accessor; and \texttt{decompose} centers, aligns and decomposes a galaxy and saves the result (Code~\ref{code:cli}). The centering and the alignment can be skipped with \texttt{-{}-no-align}, the radius used to align is chosen with \texttt{-{}-r-cut} (by default, 30~kpc, the same one used by \texttt{Aligner}) and \texttt{-{}-overwrite} allows replacing an existing file. Like the projected maps, the command line interface is an experimental feature that has been tested only in a limited way.

\begin{lstlisting}[language=bash, caption={Use of the command line interface.}, label=code:cli]
$ gchop methods
$ gchop decompose galaxy.h5 decomposed.h5 --method JEHistogram --r-cut 20
$ gchop info decomposed.h5
$ gchop plot decomposed.h5 --kind sdyn_hist2d -o plot.png
\end{lstlisting}

The methods and plots accepted by the subcommands are obtained automatically from those registered in the package, so a new decomposition method becomes available in the command line without additional changes.

\subsection{Software quality}\label{sec:quality}

The reengineering of \gchop was not limited to reorganizing and extending the code: it also aimed at making the package reliable and easy to maintain in the long term. For this purpose, every change goes through automatic checks that verify that the code works correctly, keeps a uniform style and is properly documented. The package has {341} unit tests that cover $\approx {97}$\% of the code. In addition, the style of the code and that of the documentation are evaluated (the \textit{docstrings} must follow the \texttt{NumPy} convention\footnote{\url{https://numpydoc.readthedocs.io/en/latest/format.html}}), and the documentation is generated automatically from the structure of the package. Every time the repository is modified, the tests are run in all the versions of \python with current support (from 3.11 to 3.15 at the time of this work).

With a solid design and these control practices already in place, part of the development was carried out with the assistance of \textit{Claude Code} \citep{Anthropic}. Its use relied precisely on that base: the architecture of the package was already defined after more than six years of development (the first \textit{commit} dates from September 2020), and every change proposed by the tool was reviewed and had to pass the same tests and checks as the rest of the code.

\section{Validation}\label{sec:validation}

The result of a dynamical decomposition depends on the criterion used to separate the disk from the spheroid, and there is no single accepted choice. In \gchop, each criterion is an interchangeable method applied through the same interface, so it is possible to change it, keep the rest of the analysis fixed, and measure its effect. In this section, we use that property and apply the six decomposition methods to the same galaxy from IllustrisTNG simulation.

\subsection{Decomposition of a TNG galaxy with the six methods}\label{sec:val-tng}

Comparing several decomposition methods requires applying them to the same data and obtaining the results in the same format. In \gchop, running them does not need any adaptation code: the six methods receive the same \gal, are run with \texttt{decompose()}, and return a \dgal. Therefore, applying several methods reduces to looping over a list, and the analysis written for one of them works for all. Code~\ref{code:compare} shows this with the TNG galaxy used in this section: first, we center it on the minimum of the potential and align it with the stellar angular momentum (\texttt{center\_and\_align()}), only once for all the methods; then, we decompose it with each method and, finally, we gather the stellar mass fractions in a single table. All the methods with a random component use the same seed, so two runs produce identical assignments.

\begin{lstlisting}[caption={Decomposition of the same galaxy with the six methods. All of them are run with \texttt{decompose()} and return a \dgal, so the same code summarizes their results (here, the stellar mass fractions).}, label=code:compare]
import galaxychop as gchop
import pandas as pd

# preprocessing is shared by all the methods
gal = gchop.preproc.center_and_align(gchop.read_hdf5("galaxy.h5"))

dec = gchop.decomposers
methods = {
    "JThreshold": dec.JThreshold(),
    "JHistogram": dec.JHistogram(random_state=69),
    "JEHistogram": dec.JEHistogram(random_state=69),
    "GaussianMixture": dec.GaussianMixture(random_state=69),
    "KMeans": dec.KMeans(random_state=69),
    "AutoGaussianMixture": dec.AutoGaussianMixture(random_state=69),
}

# same call and each one returns a DecomposedGalaxy
dgals = {name: method.decompose(gal) for name, method in methods.items()}

# stellar mass fraction of each component
fractions = pd.DataFrame({
    name: dgal.total_mass().loc["stars"].set_index("labels")["mf"]
    for name, dgal in dgals.items()
})
\end{lstlisting}

The output format is the same, but the meaning of the components depends on each method, and before comparing them they have to be brought to a comparable form. The methods \texttt{GaussianMixture} and \texttt{KMeans} return two unnamed groups, which we identify as disk and spheroid by their dynamics (the disk has a higher mean $j_z/j_{\mathrm{circ}}$ and a larger median radius), and \texttt{AutoGaussianMixture} returns four components (halo, bulge, cold disk, and warm disk) that we merge into disk (cold and warm) and spheroid (bulge and halo).

\begin{figure}[!t]
\centering
\resizebox{\hsize}{!}{\includegraphics{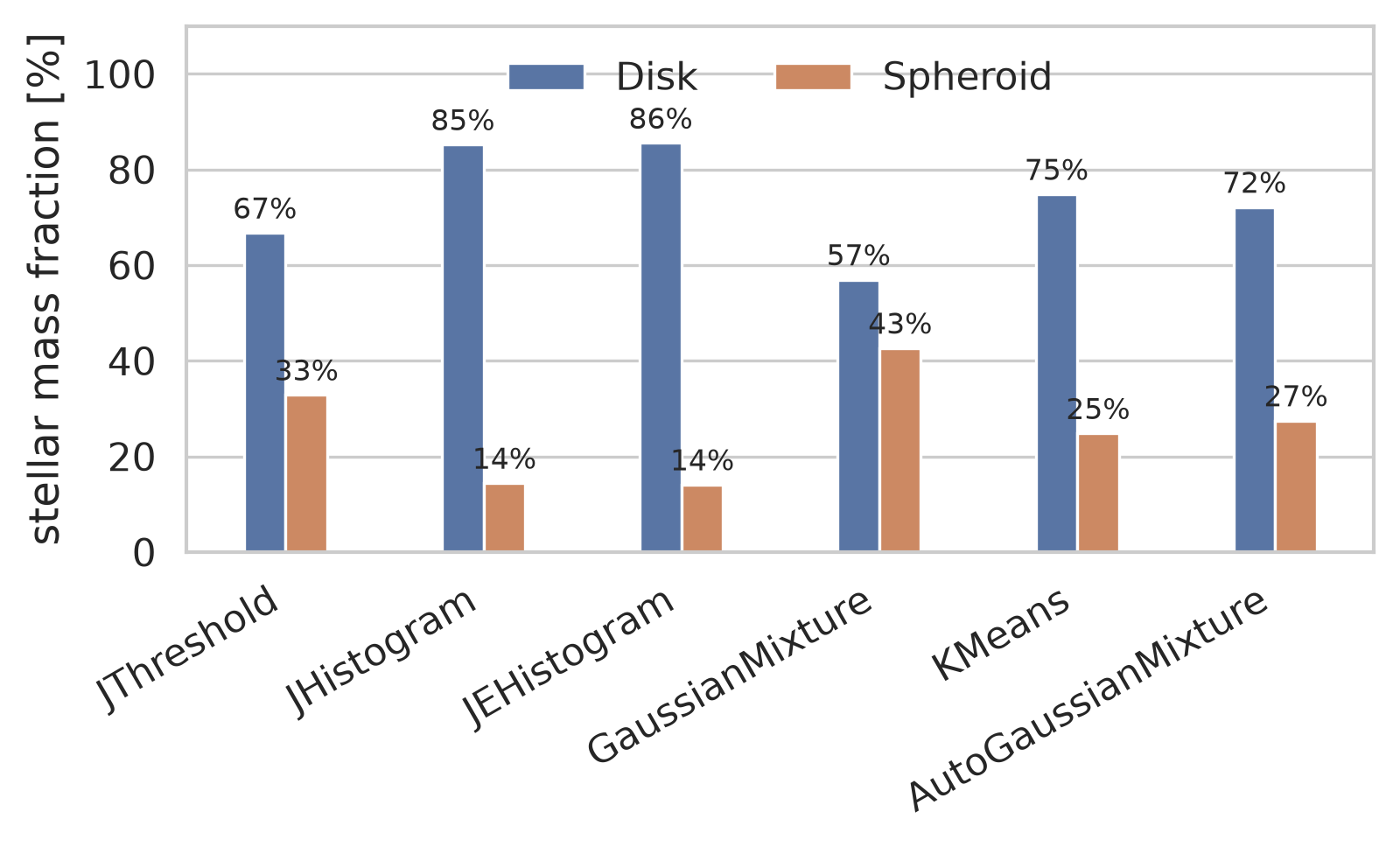}}
\caption{Stellar mass fractions of the disk and spheroid for each decomposition method in a TNG galaxy. In \texttt{AutoGaussianMixture}, the disk combines the cold and warm disks, while the spheroid combines the bulge and the halo.}
\label{fig:rev-fractions}
\end{figure}

\begin{figure*}[!t]
\centering
\resizebox{\hsize}{!}{\includegraphics{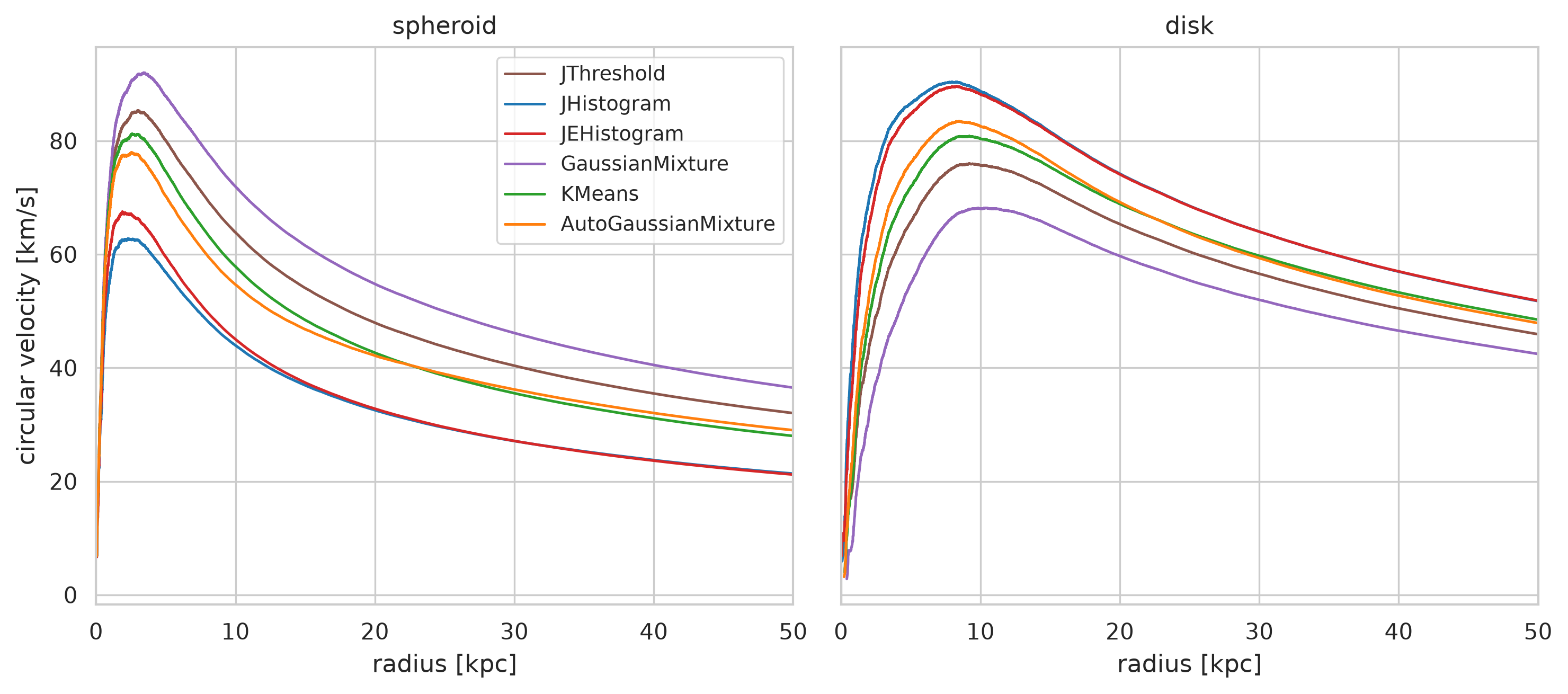}}
\caption{Circular velocity of the stellar components of the TNG galaxy, for each decomposition method. Left panel: spheroid. Right panel: disk. Each curve is computed with the mass of the component as the only source.}
\label{fig:rev-rotation}
\end{figure*}

Figure~\ref{fig:rev-fractions} shows the stellar mass fraction of each component, and Fig.~\ref{fig:rev-rotation} the circular velocity curve of each component, computed with its own mass as the only source. The stellar mass fraction of the disk goes from 57\,\% (\texttt{GaussianMixture}) to 86\,\% (\texttt{JEHistogram}), with \texttt{JThreshold} at 67\,\%, \texttt{KMeans} at 75\,\%, and \texttt{AutoGaussianMixture} at 72\,\%. The curves of the disk reach their maximum between 68 and 90\,km\,s$^{-1}$, and those of the spheroid between 63 and 92\,km\,s$^{-1}$, depending on the method, whereas the curve of the whole galaxy is almost flat, around 190\,km\,s$^{-1}$, from 10\,kpc onward.

This is what the tool makes easier: obtaining and comparing, with a few lines, the outputs of several methods on the same galaxy while keeping the semantics and terminology of the field of dynamical decomposition. In this experiment, we do not try to decide which method is more correct, because this galaxy has no true decomposition; the differences only show how much the disk fraction and the curve of each component depend on the chosen criterion. In addition, the names assigned to the groups of \texttt{GaussianMixture} and \texttt{KMeans}, and the merge of the components of \texttt{AutoGaussianMixture}, are our own decisions, which affect these values. The decompositions obtained here are also the labels used to train the example in Section~\ref{sec:transfer}.

\subsection{Transfer of the decomposition to a model with known components}\label{sec:transfer}

As mentioned in Section~\ref{sec:template}, \gchop also supports supervised methods: TemplateTransfer learns how to split a galaxy from decompositions that already exist. In this work, we use it to transfer the criterion of each decomposition method from a TNG galaxy, which has no reference truth, to an AGAMA galaxy where the component of each star is known by construction. For each of the six methods, we train a RandomForestClassifier from \sklearn with the stars of the TNG galaxy, using as labels the decomposition of that method (for AutoGaussianMixture, with its four components merged into disk and spheroid) and as variables the normalized energy, the circularity parameter $\epsilon$, and $\epsilon_r$. The hyperparameters are calibrated with a grid search and a cross validation of five folds, optimizing the F1 score of the disk, which we take as the positive class because it holds most of the stellar mass of this galaxy (between 57\% and 86\%, depending on the method) and its properties are usually the ones sought in a decomposition; as the problem has only two classes, the scores for the spheroid are also reported in Table~\ref{tab:rev-transfer}. Then, each classifier is wrapped in a TemplateTransfer, trained with the whole TNG galaxy, and applied to the AGAMA galaxy with decompose(), like any other method.

\begin{figure}[!t]
\centering
\resizebox{\hsize}{!}{\includegraphics{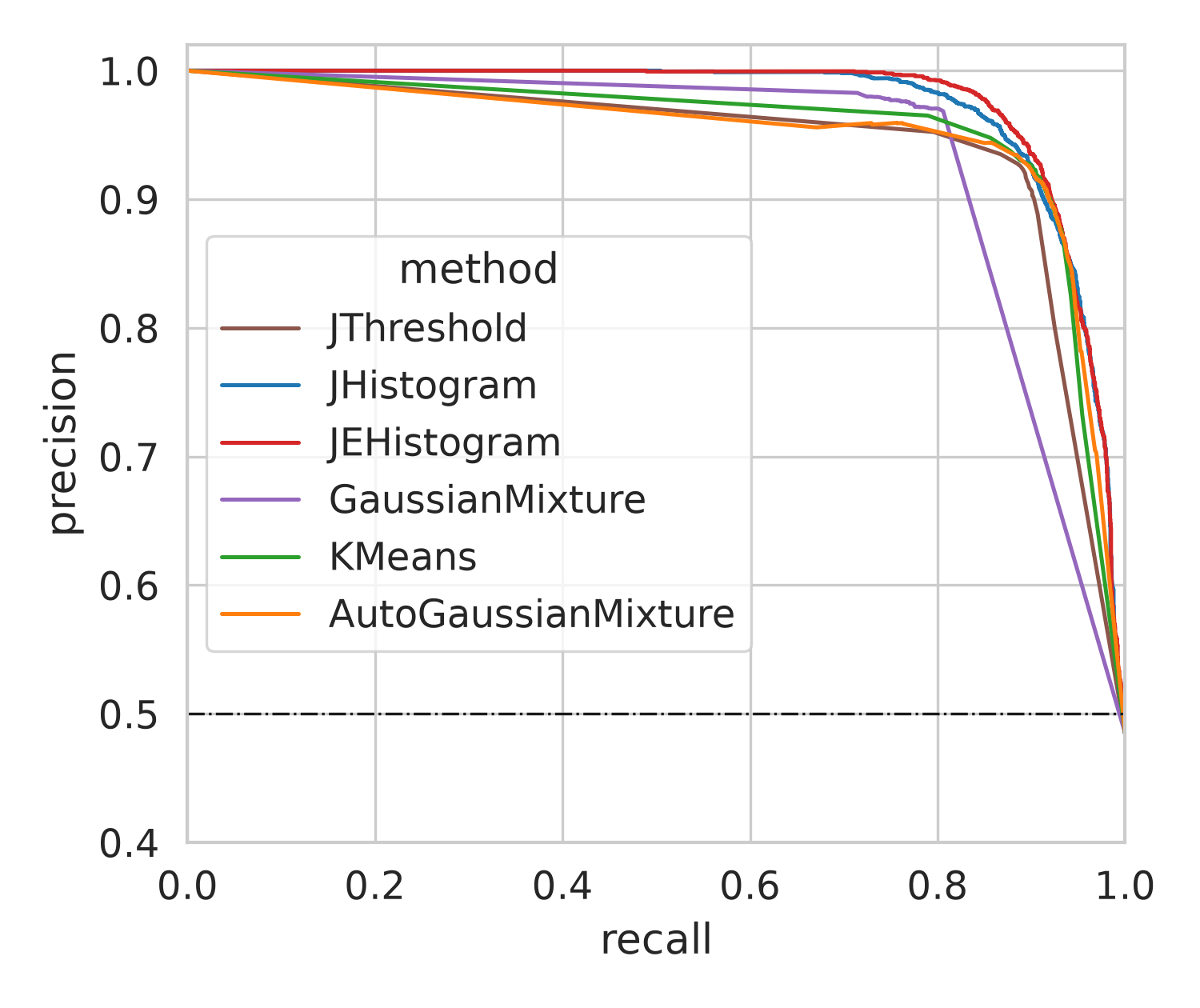}}
\caption{Precision and recall curves of the disk for the \texttt{AGAMA} galaxy \texttt{dgal\_01}, obtained with a \texttt{TemplateTransfer} that wraps a \texttt{RandomForestClassifier} trained with the decomposition of the TNG galaxy by each method. The dash-dotted line marks the level of a random classifier (the true fraction of disk stars).}
\label{fig:rev-pr}
\end{figure}

Table~\ref{tab:rev-transfer} and Fig.~\ref{fig:rev-pr} summarize the results, the latter with precision and recall curves. {The classifiers reproduce the TNG labels well: the F1 score in the cross validation goes from 0.97 to 1.00 for the disk and from 0.80 to 1.00 for the spheroid, the lowest values being those of \texttt{JHistogram} and \texttt{JEHistogram}. On \texttt{AGAMA}, all the criteria reach an average precision between 0.89 and 0.98 for the disk and between 0.84 and 0.96 for the spheroid, which means that they are compatible with the known structure of the model. The two components do not behave in the same way: at the threshold of 0.5, \texttt{JHistogram} and \texttt{JEHistogram} recover 97\% of the true disk but only 66\% and 69\% of the true spheroid, while \texttt{JThreshold}, \texttt{KMeans}, and \texttt{AutoGaussianMixture} have a similar recall for both components (0.90 to 0.92), and \texttt{GaussianMixture} shows the opposite behavior (0.77 for the disk and 0.98 for the spheroid).} This example does not aim to rank the methods: it measures how well the criterion of each one is transferred from one galaxy to another, and not the performance of the method applied directly to \texttt{AGAMA}. It is a purely illustrative exercise that uses a single galaxy from each simulation, so differences of 0.01 to 0.02 between methods are not conclusive, and the result of \texttt{AutoGaussianMixture} depends on the merge of its components. What it does show is that a supervised decomposer fits into the same interface as the unsupervised ones, and that this transfer is a viable way to evaluate them when models with known components are available.

\begin{table*}[!t]
% ELIMINADO: \caption{Metrics of the transfer experiment. The first column is the F1 score of the disk in the cross validation on the TNG galaxy (mean $\pm$ standard deviation over the 5 folds). The other columns are the metrics on the \texttt{AGAMA} galaxy: average precision (AP, the area under the precision and recall curve), and precision, recall, and F1 score of the disk with a threshold of 0.5.}
\caption{Metrics of the transfer experiment. Each metric has one column for the disk and one for the spheroid, taken as the positive class in each case. The first metric is the F1 score of that component in the cross validation on the TNG galaxy (mean over the five folds; the standard deviation is at most 0.02 and is not shown). The other metrics are computed on the \texttt{AGAMA} galaxy: average precision (AP, the area under the precision and recall curve), and precision, recall, and F1 score with a threshold of 0.5.}
\centering
{\input{tables/transfer_metrics.tex}}
\label{tab:rev-transfer}
\end{table*}

\section{Discussion and conclusions}\label{sec:discussion}

In this work, we presented a refactoring of \gchop, a \python library for the dynamical decomposition of galaxies from simulations, which implements the methods of \citet{Abadi2003, Marinacci2014, Du2019} and \citet{Cristiani2024}. The new version offers uniform interfaces for the preprocessors and the decomposers, which are combined in \textit{pipelines}, and relies on \texttt{NumPy}, \texttt{Pandas}, \texttt{Astropy}, \sklearn, \texttt{Numba}, and \texttt{Seaborn}.

Each limitation of the previous version has an answer. The centering on the center of mass corrects the velocities without requiring the potential; the \texttt{NumPy} and \texttt{Numba} \textit{backends} replace the \texttt{Fortran90} subroutine and remove the need for compilers at installation; \dgal keeps the membership probabilities and is saved in a versioned \texttt{HDF5} format, with a command line interface; and we fixed an error in the common decomposition flow that could assign particles to the wrong component.

The experiments show two things. The \texttt{Numba} \textit{backend} computes the potential between 3 and 24 times faster than the \texttt{NumPy} one (from $10^3$ to $10^4$ particles), and the uniform interface makes it possible to apply the six methods to the same galaxy with a few lines of code and to compare their results. In addition, \texttt{TemplateTransfer} showed that a supervised decomposer fits into the same interface. This last one is an illustrative example, with a single galaxy from each simulation, and it does not allow us to conclude which method is better.

Among the current limitations, the potential still grows as $\mathcal{O}(N^2)$, which makes galaxies with more than $10^7$ particles difficult to process. As future work, we plan an approximate computation of the potential \citep[for example, with tree algorithms][]{Barnes-1986}, new decomposition methods, such as those that identify bars, and a systematic analysis of the probabilistic masses of the components. The quality of the code is described in Section~\ref{sec:quality}.

In addition, \gchop opens the possibility of studying the transfer of decomposition criteria in a systematic way, which is beyond the scope of this work. Our example in Section~\ref{sec:transfer} uses a single galaxy from each simulation; nevertheless, the same tools allow us to 1) train \texttt{TemplateTransfer} with large samples of galaxies that cover different masses and morphologies, 2) evaluate it on several models with known components, splitting the sample by galaxy, and 3) measure how the results change with the resolution, the simulation, and the classifier. Such a study would show under which conditions a criterion learned in one set of galaxies can be reliably applied to another.

\gchop is free software under the MIT license \citep{mit_license}. The source code, the installation instructions, and the links to the documentation and tutorials are available at \url{https://github.com/vcristiani/galaxy-chop}. The \texttt{AGAMA} models are those of \citet{Cristiani2024}, and the TNG100 data are public \citep{Nelson2019}. The \textit{notebooks} of the experiments of this work are available at {\small\url{https://gist.github.com/leliel12/d359fca7875ce860287851e635e72f56}}.

\begin{acknowledgements}
This work was partially supported by the Consejo Nacional de Investigaciones Científicas y Técnicas (CONICET) and Comisión Nacional de Actividades Espaciales (CONAE). V.A.C, B.C. and D.S. were supported by CONICET fellowships.

The project was developed within the framework of the PhD course \textit{Advanced Software Design Techniques}, at the Facultad de Matemática, Astronomía, Física y Computación (FAMAF).

During the preparation of this work, the authors used ChatGPT (OpenAI) and Claude (Anthropic) to improve the clarity and correctness of the text. The authors reviewed and edited the content and take full responsibility for this article.
\end{acknowledgements}

\bibliographystyle{aa}
\bibliography{bibliography}

\end{document}

%% file: tables/transfer_metrics.tex
\begin{tabular}{l|cc|cc|cc|cc|cc}
\hline\hline
 & \multicolumn{2}{c|}{\textbf{CV F1}} & \multicolumn{2}{c|}{\textbf{AP}} & \multicolumn{2}{c|}{\textbf{Precision}} & \multicolumn{2}{c|}{\textbf{Recall}} & \multicolumn{2}{c}{\textbf{F1}} \\
 & Disk & Spher. & Disk & Spher. & Disk & Spher. & Disk & Spher. & Disk & Spher. \\
\hline
JThreshold & 1.000 & 1.000 & 0.912 & 0.899 & 0.903 & 0.907 & 0.901 & 0.909 & 0.902 & 0.908 \\
JHistogram & 0.969 & 0.795 & 0.973 & 0.953 & 0.728 & 0.962 & 0.973 & 0.658 & 0.833 & 0.781 \\
JEHistogram & 0.970 & 0.799 & 0.976 & 0.958 & 0.745 & 0.961 & 0.970 & 0.687 & 0.843 & 0.801 \\
GaussianMixture & 0.995 & 0.994 & 0.885 & 0.838 & 0.976 & 0.816 & 0.765 & 0.982 & 0.858 & 0.892 \\
KMeans & 0.998 & 0.993 & 0.935 & 0.923 & 0.904 & 0.920 & 0.917 & 0.908 & 0.910 & 0.914 \\
AutoGaussianMixture & 0.996 & 0.988 & 0.931 & 0.933 & 0.905 & 0.921 & 0.917 & 0.909 & 0.911 & 0.915 \\
\hline
\end{tabular}